\documentclass[format=acmsmall, review=false, screen=true]{acmart}

\usepackage{multirow}
\usepackage[most]{tcolorbox}
\usepackage{pgfplots}
\usepackage{subcaption}
\pgfplotsset{compat=1.18}
\usepgfplotslibrary{statistics}
\usepackage{booktabs}
\usepackage{tabularx}
\usepackage{tikz}

\definecolor{rating1}{gray}{0.96}
\definecolor{rating2}{gray}{0.80}
\definecolor{rating3}{gray}{0.60}
\definecolor{rating4}{gray}{0.36}
\definecolor{rating5}{gray}{0.12}

\AtBeginDocument{%
  }

\begin{document}

\title{From Technical Fit to Contributor Fit: A Human Factor-Aware Approach to Open-Source Software Project Recommendation}

\author{Shashiwadana Nirmani}
\affiliation{%
  \institution{Deakin University}
  \country{Australia}
}
\email{s.dona@research.deakin.edu.au}

\author{Hourieh Khalajzadeh}
\affiliation{%
  \institution{Deakin University}
  \country{Australia}
}
\email{hourieh.khalajzadeh@deakin.edu.au}

\author{Mojtaba Shahin}
\affiliation{%
  \institution{RMIT University}
  \country{Australia}
}
\email{mojtaba.shahin@rmit.edu.au}

\author{Xiao Liu}
\affiliation{%
  \institution{Deakin University}
  \country{Australia}
}
\email{xiao.liu@deakin.edu.au}

\renewcommand{\shortauthors}{Nirmani et al.}

\begin{abstract}
Finding suitable open-source software (OSS) projects is challenging as the number of available repositories continues to grow. Existing OSS project recommendation systems primarily rely on contributors’ historical activities and repository characteristics to identify suitable projects. However, considering technical aspects alone may not fully capture the range of factors influencing contributors’ project selection decisions. Hence, we propose a human factor-aware OSS project recommendation approach that incorporates contributors’ motivations and preferred team dynamics alongside technical factors. Building on the existing GHTRec recommendation approach, we introduce a human factor compatibility module informed by our previous empirical studies of OSS practitioners. We operationalise human factors as measurable repository characteristics extracted from GitHub features such as metadata, documentation, and commit histories. We evaluated the approach through a user study involving 23 software practitioners, comparing technical factor-based and human factor-aware recommendations. Overall, 47.82\% of human factor-aware recommendations received high or very high relevance ratings, compared with 33.05\% of technical factor-based recommendations. Similarly, 45.22\% of human factor-aware recommendations received high or very high contribution likelihood ratings, compared to 25.22\% of technical factor-based recommendations. These findings demonstrate how incorporating human factors can extend OSS project recommendations beyond technical matching and improve practitioners’ perceived relevance and likelihood of contributing.

\end{abstract}

\maketitle
\section{Introduction}
Open-source software (OSS) has become a central part of modern software development, with participation continuing to grow rapidly worldwide. According to GitHub’s Octoverse 2025 report, a new developer joins GitHub every second, and more than 230 new repositories are created every minute \cite{githubOctoverse2025}. This rapid growth provides software practitioners with increasing opportunities to collaborate, and contribute to OSS projects. At the same time, the large and continually expanding number of repositories makes identifying suitable projects increasingly challenging. Contributors have to navigate repositories that differ in technical scope, maturity, collaboration, and communication practices within the community \cite{qiu2019signals,nirmani2026motivateswhomsurveynewcomers,nirmani2026beyond}.

To help contributors find suitable projects, researchers have developed several GitHub project recommendation systems. Existing approaches infer contributor preferences from historical activities such as starring, forking, creating repositories, opening issues, and submitting pull requests \cite{liao2023graph,lin2022open,fu2023graph}. They also use repository information such as programming languages, descriptions, README files, topics, and popularity \cite{liao2023graph,lin2022open, fu2023graph}. These approaches are useful for finding projects that match a contributor’s technical interests and experience. However, technical fit alone may not fully explain why a contributor chooses one project over another.

OSS contribution is a collaborative and often globally distributed activity \cite{trinkenreich2020hidden}. Practitioners participate for different reasons, including learning, career advancement, enjoyment, and networking. These motivations can influence what they expect from a project \cite{nirmani2026motivateswhomsurveynewcomers}. In addition, contributors interact with project communities through issues, pull requests, discussions, and other collaborative mechanisms. Characteristics such as responsiveness, clarity of maintainer replies, active participation, and contribution practices can therefore shape perceptions of whether a community is suitable to join \cite{nirmani2026beyond}. Despite their importance in OSS participation, these human factors have received limited consideration in existing automated project recommendation approaches.

In this study, we propose a human factor-aware OSS project recommendation approach that integrates technical factors with practitioners’ motivations and team dynamics preferences. We adopt the existing GHTRec’s \cite{zhou2021ghtrec} BERT-based topic prediction model as the technical recommendation baseline and extend it with a human factor compatibility module. The proposed approach extracts observable repository characteristics from GitHub metadata, documentation, source code, commit histories, pull requests, and issue discussions. These characteristics are mapped to practitioners’ motivations and team dynamics preferences using importance weights derived from our previous empirical studies \cite{nirmani2026motivateswhomsurveynewcomers, nirmani2026beyond}. Candidate repositories are then re-ranked by combining technical factors with motivation and team-dynamics compatibility.

Our proposed approach moves beyond recommending projects solely on the basis of what a contributor has previously worked on or which technologies they use. Instead, it aims to capture whether a repository is technically relevant and whether its characteristics and collaborative environment align with what motivates the contributor to participate. By operationalising empirically identified human factors as measurable repository signals, this work provides a concrete mechanism for incorporating collaborative and motivational fit into automated OSS project recommendation.

To evaluate our approach, we conducted a user study involving 23 software practitioners. Each participant evaluated 10 personalised OSS project recommendations, including five based solely on technical factors and five incorporating human factors alongside technical factors. Participants rated each recommendation based on its relevance to their interests and their likelihood of contributing to the project. The results showed that recommendations incorporating human factors received higher ratings on both measures. Specifically, 47.82\% of human factor-based recommendations received high or very high relevance ratings, compared to 33.05\% of technical factor-based recommendations. Similarly, 45.22\% of human factor-based recommendations received high or very high contribution likelihood ratings, compared to 25.22\% of technical factor-based recommendations.

These findings suggest that considering contributors' motivations and preferred team dynamics can help identify OSS projects that practitioners perceive as suitable for them. The larger difference observed in contribution likelihood also suggests that human factors may be particularly important in influencing whether practitioners would consider contributing to a recommended project, rather than simply whether they find it technically relevant. Our work therefore highlights the importance of considering both technical and human factors when developing and evaluating OSS project recommendation systems.

The main contributions of this work are:
\begin{itemize}
    \item A human factor-aware OSS project recommendation approach that extends the existing GHTRec recommendation system by integrating technical factors with contributors' motivations and preferred team dynamics.
    \item An operationalisation of empirically identified human factors into measurable repository characteristics using publicly available GitHub features such as metadata, documentation, commit histories, pull requests, and issue discussions.
    \item An empirical evaluation involving 23 software practitioners, comparing recommendations based solely on technical factors with those incorporating motivations and team dynamics, considering both perceived project relevance and likelihood of contributing.
    \item Practical insights and implications for human factor-aware OSS recommendation systems, highlighting the importance of human factors in OSS contributions, the challenges of measuring human factors using repository data, and potential directions for improving these measurements through longitudinal analysis and LLM-based assessments.
\end{itemize}

The remainder of this paper is organised as follows. Section \ref{related_work} outlines the Related Work, Section \ref{method} presents the Approach, Section \ref{Implementation Details} presents Empirical Foundations and Implementation Details, Section \ref{evaluation} presents the Evaluation, Section \ref{discussion} outlines the Discussion, and Section \ref{threats} discusses the Threats to Validity. Finally, Section \ref{conclusion} concludes the paper and outlines some potential future work.


\section{Related Work} \label{related_work}
\subsection{OSS Project Recommendation Systems}
The large number of repositories hosted on OSS platforms such as GitHub makes identifying projects that match an individual practitioner's interests and experience challenging. Hence, several studies have explored ways to recommend suitable OSS projects to developers. Existing approaches have primarily relied on technical characteristics obtained from practitioners' past contributions and relationships between practitioners and repositories to model practitioners' preferences and identify relevant projects \cite{nirmani2025systematic}.

Existing GitHub project recommendation approaches infer developers’ preferences from their historical interactions with repositories. Xu et al. \cite{xu2023personalized} used developers’ historical repository interactions and repository descriptions for project recommendation. Their approach learns developers’ long- and short-term interests from their interaction sequences and combines them with textual features extracted from repository descriptions to recommend suitable repositories. Liao et al. \cite{liao2023graph} used developers’ Create, Pull Request, Fork, and Star behaviours, together with repository About, README, source code, and programming language information, to model developers’ preferences and recommend suitable repositories using a graph convolutional network. Similarly, Lin et al. \cite{lin2022open} proposed a personalised GitHub project recommendation approach based on Create, Fork, Star, Issue, and Pull Request activities. Their approach uses these historical interactions and collaboration relationships to construct a heterogeneous information network and learn developer and repository representations for project recommendation. Fu et al. \cite{fu2023graph} also considered both repository content and developers’ historical interactions. Their approach uses repository topics, programming languages, and README files, and models the sequence of developers’ repository interactions to capture relationships between repositories and changes in developer preferences over time. CodeCompass instead applies natural language processing to GitHub information and uses techniques such as stemming and lemmatisation to identify semantic relationships in repository-related textual information for repository recommendation to practitioners \cite{phatangare2024codecompass}.

Ford et al. \cite{ford2022reboc} proposed ReBOC, a recommender system designed to help contributors identify suitable Open-Source Software for Social Good (OSS4SG) projects. ReBOC ranks projects by combining four signals derived from contributors’ previous GitHub activity and candidate repository characteristics: programming language experience, interests inferred from project descriptions and topics, prior social ties with project owners, and the recency of project activity. The individual signal scores are aggregated into a cumulative score to rank candidate projects. Their offline evaluation showed that recency was particularly influential, with the combined approach achieving a hit rate of up to 63\% for the Top-20 recommendations. Shen et al. \cite{shen2024multi} proposed a two-stage recommendation approach that considers changes in developer communities and projects over time. The approach first recommends projects to developer communities based on programming language and profession matching while considering project diversity. It then recommends projects to individual developers based on their experience in programming languages, professional expertise, and social connections with other developers participating in the projects. 

GHTRec is a personalised recommendation service for identifying GitHub trending repositories that align with developers’ topic preferences \cite{zhou2021ghtrec}. GHTRec first uses a BERT-based model to predict repository topics from the repository description and README file. It then derives a developer’s topic preferences from repositories to which the developer has historically committed by predicting topics. Candidate trending repositories are subsequently re-ranked according to their similarity with the identified developer’s topic preferences. GHTRec’s BERT-based model achieved a success rate of 0.820, precision of 0.225, and recall of 0.735 when predicting the top five topics. In this study, we adopt GHTRec's BERT-based topic prediction model as the technical baseline recommender system. \textcolor{black}{This model was selected as its source code is publicly available, and it had the highest top-5 success rate for topic prediction among the methods evaluated by Zhou et al \cite{zhou2021ghtrec}.} We extend it by incorporating human factors related to practitioners’ motivations and team dynamics.

Overall, existing OSS project recommendation systems predominantly model technical fit using contributors’ historical activities, repository content, skills, and social connections. While these approaches improve technical relevance, they provide limited consideration of human factors such as contributors' motivations and team dynamics that may influence project selection.

\subsection{Motivations and Team Dynamics in OSS Project Selection}

human factors such as contributors’ motivations and their perceptions of project communities can influence OSS participation and project selection \cite{nirmani2026motivateswhomsurveynewcomers,nirmani2026beyond}. Existing literature shows that OSS contributors participate for diverse reasons and that these motivations can evolve with experience. Gerosa et al. \cite{gerosa2021shifting} examined how motivations for OSS contribution shift over time, considering factors such as learning, reputation, career, altruism, kinship, fun and pay. Similarly, Huang et al. \cite{huang2021leaving} investigated motivations and challenges associated with contributing to OSS for social good. The results revealed that contributors may engage with OSS for different personal, professional, and community oriented reasons. Ye and Kishida \cite{ye2003toward} identified learning as an important intrinsic motivation and suggested that projects can support newcomers by modular system design that provides tasks of increasing complexity. Wu et al. \cite{wu2007empirical} found that both altruistic and financial motivations influence contributors’ continued participation, while Roberts et al. \cite{roberts2006understanding} examined how intrinsic and extrinsic motivations relate to participation and performance in OSS projects. These findings suggest that contributors do not necessarily evaluate OSS projects in the same way, as the characteristics they value may depend on what motivates them to participate. These findings suggest that contributors do not necessarily evaluate OSS projects in the same way, as the characteristics they value may depend on what motivates them to participate.

Project selection is also influenced by the social and collaborative environment surrounding an OSS project \cite{nirmani2026beyond}. Qiu et al. \cite{qiu2019signals} revealed that potential contributors examine a range of signals when choosing projects, including project activity, documentation, and characteristics of the surrounding community. Steinmacher et al. \cite{steinmacher2019overcoming} showed that social barriers, including communication difficulties and insufficient support, can hinder participation in OSS projects. Communication quality is particularly important in distributed OSS environments. Miller et al. \cite{miller2022did} demonstrated how toxic interactions can emerge in OSS discussions, while Jamieson et al. examined how value-related discussions in GitHub issues are associated with contributor turnover \cite{jamieson2024predicting}. Recent work has also highlighted the importance of psychological safety for sustaining participation in pull-based OSS projects \cite{sesari2025safe}. Together, these studies indicate that responsiveness, communication quality, support, and the broader collaboration environment can influence whether contributors choose to engage with and remain in an OSS project.

In our previous work, we investigated these human factors more directly in the context of OSS project selection. First, our study of 208 software practitioners examined how contributors’ motivations relate to their preferences for repository characteristics. We found statistically significant correlations between motivations and repository characteristics such as having clear contribution guidelines, supporting multilingual documentation, project age, and the availability of an external project webpage \cite{nirmani2026motivateswhomsurveynewcomers}. In a subsequent study with \textcolor{black}{a new sample of} 198 OSS practitioners, we examined the team dynamics contributors consider when selecting projects. Practitioners particularly valued communication and responsiveness-related repository characteristics, including consistency of receiving responses, clarity and simplicity of replies, tone of communication, active member participation, and activity in issue and pull-request discussions. We further found that the importance placed on these team dynamics varied according to contributors’ motivations \cite{nirmani2026beyond}. These findings provide empirical evidence that OSS project selection involves not only technical fit, but also motivational fit and compatibility with the project’s collaborative environment, motivating their integration into the recommendation approach proposed in this study.

\section{Approach} \label{method}

\begin{figure}
    \centering
    \includegraphics[width=1\linewidth]{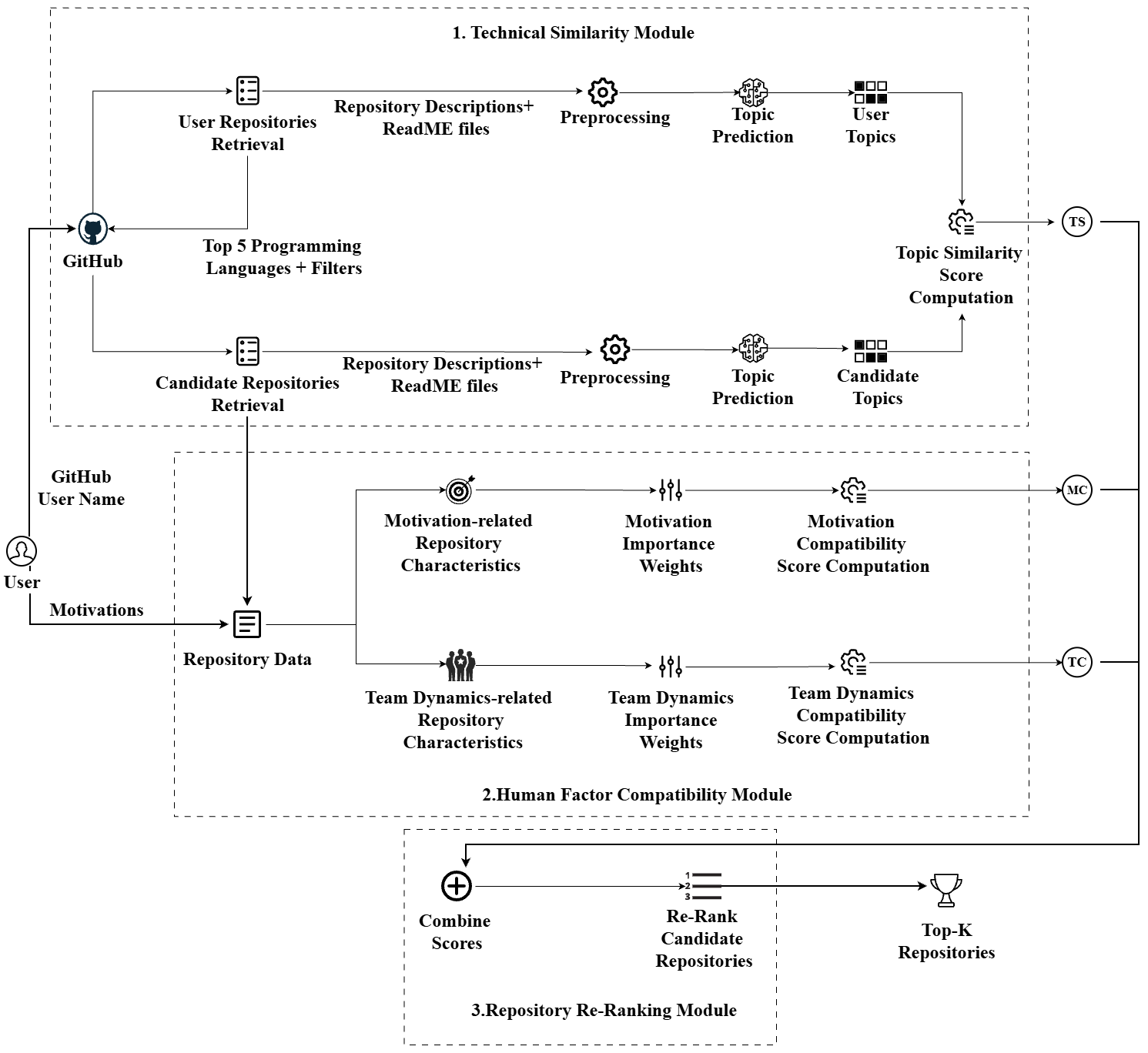}
    \caption{Our Approach}
    \label{fig:placeholder}
\end{figure}

Our approach recommends OSS projects by combining technical factors with compatibility with users’ motivations and preferred team dynamics. As illustrated in Figure \ref{fig:placeholder}, it comprises three modules:  1) Technical Similarity Module, 2) Human Factor Compatibility Module, and 3) Repository Re-ranking Module. Given a user’s GitHub username and selected motivations, the system retrieves their repository history, identifies candidate repositories, computes technical and human-factor scores for each candidate, and recommends the highest-ranked projects. Section \ref{Implementation Details} describes the empirical foundations and configuration choices underlying these computations.

\subsection{Technical Similarity Module}

In this study, we adopted the GHTRec system \cite{zhou2021ghtrec} as the technical foundation of our recommendation system. GHTRec is a topic-based recommendation approach that models the alignment between developers and repositories using semantic representations. Specifically, we use its BERT-based topic prediction mechanism to extract topic representations from repository descriptions and README files, and its similarity computation strategy to measure the alignment between user interests and candidate repositories. These topic representations serve as the technical relevance signal in our system. 

\subsubsection{User and Candidate Repository Retrieval}
Given a user’s GitHub username, the system first retrieves their 30 most recently created public repositories using the GitHub REST API \cite{github_rest_api_2026}. For each repository, the system collects its description and README file and concatenates them for topic prediction. In addition, the system extracts the primary programming language of each repository and aggregates the unique languages across all retrieved repositories.

For each of the user’s top five programming languages, the system queries the GitHub Repository Search API to retrieve candidate repositories. Candidates must have at least 2,000 stars, at least 500 forks, and pushes after 1 January 2025. They must also contain at least one issue labelled “help wanted” or “good first issue”. Search results are ordered by descending star count, and duplicates across languages and search conditions are removed.

\subsubsection{Repository Text Preprocessing}
\textcolor{black}{After retrieval, both user and candidate repositories are preprocessed to remove noise.} We extended GHTRec’s preprocessing pipeline to handle GitHub-specific formatting. The pipeline processes the concatenated description and README text by removing basic Markdown syntax, HTML tags, hyperlinks, and stop words, performing lemmatisation, converting text to lowercase, and truncating the processed text to the first 512 tokens. Our additional preprocessing removes Markdown images and badges, fenced and indented code blocks, raw URLs, HTML entities, non-English characters, and redundant punctuation and whitespace. Markdown tables are converted into plain text by removing formatting symbols while retaining their textual content.

\subsubsection{Topic Prediction}

The preprocessed text is passed to the GHTRec’s BERT-based topic prediction model. The same procedure is applied to both the user repositories and candidate repositories, producing comparable topic representations.

\subsubsection{Topic Similarity Score Computation}

GHTRec’s topic similarity computation is then applied to compare the predicted topic representations of the user's repositories with those of each candidate. The resulting technical factor similarity score (TS) is subsequently combined with human factor compatibility during repository re-ranking.

\subsection{Human Factor Compatibility Module}

The human factor compatibility module computes two scores: motivation compatibility and team dynamics compatibility. Repository characteristics are extracted from GitHub metadata, repository files, commit histories, pull requests, and issue discussions. Feature scores are expressed within $[0,1]$ range and combined using motivation-specific importance weights. The selection of repository characteristics and derivation of weights are described in Sections \ref{emp-selection of repo} and \ref{emp-importance weights}.
 
\subsubsection{Motivation-related Repository Characteristics.} \label{identfying motivations-project char}

\textcolor{black}{The motivation compatibility sub-module uses five repository characteristics to assess how well each candidate project aligns with a user’s selected motivations. Table \ref{tab:motivation_characteristics} summarises these characteristics and their corresponding GitHub information sources.}


\begin{table}[t]
\caption{Repository characteristics used in the motivation compatibility sub-module.}
\label{tab:motivation_characteristics}
\centering
\small
\begin{tabular}{p{3.6cm}p{5.0cm}p{4.2cm}}
\toprule
\textbf{Motivation-related Repository Characteristics} & \textbf{Descriptions} & \textbf{GitHub Information Sources} \\
\midrule
Project age &
Indicates whether a repository is relatively new or mature based on its creation date. &
Repository metadata (creation date) \\ \midrule

Having clear contribution guidelines &
Measures the availability of clear contribution guidelines, such as contributing instruction files, issue templates, and pull request templates. &
Availability of guideline files (e.g., \texttt{CONTRIBUTING.md}, issue templates, PR templates) \\ \midrule

Multilingual documentation support&
Identifies whether the project provides documentation in multiple languages to improve accessibility for international OSS practitioners. &
README files and documentation in multiple languages\\ \midrule

Having source code comments &
Measures the level of inline documentation within the source code using comment density. &
Repository source code files\\ \midrule

External project webpage &
Indicates whether the repository provides an external project website for additional project information. &
Repository metadata (homepage URL) \\
\bottomrule
\end{tabular}
\end{table}

\textbf{Project Age.} The repository creation date is obtained through the GitHub GraphQL API. Repositories created within the last three years receive a score of 1, whereas older repositories receive 0.

\textbf{Having External Project Webpage.} The system retrieves the repository homepage URL through the GitHub GraphQL API. Repositories specifying a homepage URL receive a score of 1, whereas repositories without one receive 0.

\textbf{Having Clear Contribution Guidelines.} The availability of onboarding resources is quantified using three commonly adopted repository artefacts: a \texttt{CONTRIBUTING} file, issue templates, and pull request templates. To improve robustness across repositories, each artefact is detected using multiple naming conventions and common repository locations. Specifically, contribution guidelines are identified by matching \texttt{CONTRIBUTING} files irrespective of file extension or directory location, while issue templates and pull request templates are detected using their standard GitHub locations (e.g., \texttt{.github/ISSUE\_TEMPLATE} and \texttt{.github/PULL\_REQUEST\_TEMPLATE}) together with commonly used naming variations. A contribution guideline score is then computed as the proportion of these artefacts present in the repository:

\begin{equation}
G=\frac{N_{\mathrm{present}}}{3},
\label{eq:guideline_score}
\end{equation}

where $N_{\mathrm{present}}$ denotes the number of onboarding artefacts available in the repository. Consequently, repositories containing none, one, two, or all three onboarding artefacts receive guideline scores of 0, 0.33, 0.67, and 1.0, respectively.

\textbf{Multilingual Documentation Support.} The system identifies language-specific README filenames, such as \texttt{README\_zh.md}, and references to alternative README files within the main README. When multiple README versions are detected, their contents are retrieved and analysed alongside the main README. A repository receives a score of 1 if non-English Unicode scripts occur in any of these files; otherwise, it receives 0.

\textbf{Having Source Code Comments.} Having sufficient source code comments is quantified using comment density. To select a representative source file, system recursively traverses the repository tree to identify files written in supported programming languages. Files in directories associated with generated code, dependencies, documentation, examples, tests, fixtures, and other non-production artefacts are excluded. The remaining candidate files are ranked by prioritising files located in commonly used source code directories, such as \texttt{src}, \texttt{source}, \texttt{lib}, and \texttt{app}, as well as shallower paths, commonly used implementation filenames, and files of a suitable size. The highest-ranked readable source file is selected for analysis.

Comment lines are identified using language-specific comment syntax, including \texttt{\#}, \texttt{//}, \texttt{/* ... */}, \texttt{--}, \texttt{\%}, and apostrophe-based comments. Lines containing both source code and an inline comment are counted as both code and comment lines. Blank lines are excluded. The comment density, $D$, is calculated as follows:

\begin{equation}
D =
\frac{N_{\mathrm{comment}}}
{N_{\mathrm{comment}} + N_{\mathrm{code}}},
\label{eq:comment_density}
\end{equation}

where $N_{\mathrm{comment}}$ denotes the number of comment lines and $N_{\mathrm{code}}$ denotes the number of code lines in the selected source file.

Repositories with comment densities below 20\% receive proportional scores, while those with densities of at least 20\% receive 1. Section \ref{emp-feature_selection} explains the selection of this threshold. The normalised comment score is therefore calculated as:

\begin{equation}
C =
\min\left(
\frac{D}{0.20},
1
\right),
\label{eq:comment_score}
\end{equation}

where $C$ denotes the normalised comment density score. This transformation maps comment density to the range $[0,1]$.

\subsubsection{ Motivation Compatibility Score Computation} \label{Motivation Compatibility Score}

For each motivation selected by the practitioner, the corresponding repository characteristics are multiplied by their empirically derived importance weights. The motivation compatibility score is then computed as:

\begin{equation}
MC =
\frac{
\displaystyle
\sum_{m \in M}
\sum_{c=1}^{K}
w_{m,c}f_c
}{
N
},
\label{eq:motivation_compatibility}
\end{equation}

where $MC$ denotes the motivation compatibility score, $M$ is the set of motivations selected by the practitioner, $N$ is the number of selected motivations, $w_{m,c}$ is the normalised importance weight of repository characteristic $c$ for motivation $m$, $f_c$ is the normalised feature value of repository characteristic $c$, and $K$ is the total number of repository characteristics. 

Table \ref{tab:motivation_mapping} in Section \ref{emp-selection of repo} presents the associations between practitioners’ motivations and repository characteristics. Section \ref{emp-importance weights} describes how the motivation importance weights were empirically derived.

\subsubsection{Team Dynamics-related Repository Characteristics} \label{Team Dynamics Relevant Repository Characteristics}


\textcolor{black}{The team dynamics compatibility module uses four repository characteristics to assess how well each candidate project’s team dynamics align with a user’s selected motivations. Table \ref{tab:team_characteristics} summarises these characteristics and their corresponding GitHub information sources.}

\begin{table*}[t]
\caption{Repository characteristics used in the team dynamics compatibility sub-module.}
\label{tab:team_characteristics}
\centering
\small
\begin{tabular}{p{3.7cm} p{5.3cm} p{4cm}}
\toprule
\textbf{Team Dynamics-related Repository Characteristics} &
\textbf{Descriptions} &
\textbf{GitHub Information Sources} \\
\midrule

Frequency of merging pull requests &
Measures how frequently pull requests are merged, indicating active project maintenance and acceptance of contributions. &
Pull request history \\ \midrule

Having active members contributing regularly &
Measures whether the repository has active contributors who regularly participate in project development. &
Commit history and contributor activity \\ \midrule

Level of activity in issue or pull request discussions &
Measures the level of collaboration by analysing participation in issue and pull request discussions. &
Issues and pull request discussions \\ \midrule

Clarity and simplicity of replies &
Measures how clearly and simply maintainers respond to contributors in issue discussions. &
Issue discussion comments \\ 

\bottomrule
\end{tabular}
\end{table*}

\textbf{Frequency of Merging Pull Requests.}
The frequency of merging pull requests is measured over a 30-day observation window. The normalised score is:

\begin{equation}
F_{\mathrm{PR}}=
\min\left(
\frac{N_{\mathrm{merged}}}{30},
1
\right),
\label{eq:pr_frequency_score}
\end{equation}

where $F_{\mathrm{PR}}$ denotes the normalised pull request merging frequency score and $N_{\mathrm{merged}}$ is the number of pull requests merged during the 30-day observation window. 
The threshold selection is described in Section \ref{emp-feature_selection}.

\textbf{Having Active Members Contributing Regularly.} Having active members contributing regularly is also measured using commit activity over a 30-day observation window. Automated accounts are excluded by filtering contributors associated with bot accounts, including GitHub Actions, Dependabot, Renovate, and other automation services. Within the observation window, an \textit{active contributor} is defined as a non-bot contributor who made at least one commit, while a \textit{regular contributor} is defined as an active contributor who contributed during at least two distinct calendar weeks. The repository characteristic is then normalised to the range $[0,1]$ as follows:

\begin{equation}
F_{\mathrm{AM}}=
\begin{cases}
\dfrac{N_{\mathrm{regular}}}{N_{\mathrm{active}}}, & N_{\mathrm{active}}>0,\\[6pt]
0, & N_{\mathrm{active}}=0,
\end{cases}
\label{eq:active_members}
\end{equation}

where $F_{\mathrm{AM}}$ denotes the normalised active-members score, $N_{\mathrm{regular}}$ is the number of non-bot contributors who contributed during at least two distinct calendar weeks within the observation window, and $N_{\mathrm{active}}$ is the total number of non-bot contributors who made at least one commit during the same period. The observation window selection is described in Section \ref{emp-feature_selection}.

\textbf{Level of Activity in Issue or Pull Request Discussions.}
The level of activity in issue or pull request discussions is measured separately for issues and pull requests created during a 30-day observation window. An issue is considered active if it has received at least one comment, while a pull request is considered active if it contains at least one review thread. The issue response rate and pull request discussion rate are calculated as follows:

\begin{equation}
R_{\mathrm{issue}} =
\frac{N_{\mathrm{issues\_with\_comments}}}
{N_{\mathrm{issues}}},
\end{equation}

\begin{equation}
R_{\mathrm{PR}} =
\frac{N_{\mathrm{PRs\_with\_review\_threads}}}
{N_{\mathrm{PRs}}},
\end{equation}

where $R_{\mathrm{issue}}$ denotes the proportion of recently created issues that received at least one comment, and $R_{\mathrm{PR}}$ denotes the proportion of recently created pull requests that received at least one review thread.

The final discussion activity score is computed as the average of the available rates:

\begin{equation}
F_{\mathrm{DA}}=
\frac{R_{\mathrm{issue}}+R_{\mathrm{PR}}}{2},
\end{equation}

where $F_{\mathrm{DA}}$ denotes the normalised discussion activity score. If a repository has no issues or no pull requests during the observation window, the corresponding rate is excluded from the average. If neither issues nor pull requests are present, the repository receives a score of 0.

\textbf{Clarity and Simplicity of Replies.}
The clarity and simplicity of maintainer replies are assessed using a large language model (LLM). The evaluation is performed using discussions from up to 10 of the repository's most recently updated issues. The limit of 10 issues was determined empirically through iterative experimentation. For each issue, the most recent eligible maintainer reply is identified. A reply is considered eligible when GitHub's \texttt{authorAssociation} field identifies its author as the repository owner, a member, or a collaborator, and the reply is directed to a contributor who does not hold one of these repository associations \cite{githubGraphQL}. Bot-generated replies are excluded. The immediately preceding non-maintainer comment is used as the contributor's question or context. If no such comment is available, the issue body is used when the issue was created by a non-maintainer.

The evaluation was performed through the \texttt{llama-3.1-8b-instant} \footnote{\url{https://huggingface.co/meta-llama/Llama-3.1-8B-Instruct}} model. For each selected contributor context and maintainer reply pair, the LLM assigns separate clarity and simplicity ratings on a five-point scale. Clarity ranges from 1 (\emph{confusing}) to 5 (\emph{very clear}), while simplicity ranges from 1 (\emph{unnecessarily complex}) to 5
(\emph{very simple}). The inference configuration and final prompt are reported in Section \ref{emp-feature_selection}. The repository characteristic is then normalised to the range $[0,1]$ as follows:

\begin{equation}
F_{\mathrm{CS}}=
\frac{\overline{C}+\overline{S}}{10},
\end{equation}

where $F_{\mathrm{CS}}$ denotes the normalised clarity and simplicity score, $\overline{C}$ and $\overline{S}$ denote the average clarity and simplicity ratings, respectively. Since both ratings are assigned on a five-point scale, dividing their sum by 10 normalises the final score to the range $[0,1]$. Repositories with no eligible maintainer replies receive a score of 0.

\subsubsection{Team Dynamics Compatibility Computation.}\label{team dynamics comp-calculation}

Team dynamics compatibility is calculated using the same weighted aggregation procedure as motivation compatibility (Section \ref{Motivation Compatibility Score}). For each selected motivation, the team dynamics feature values are multiplied by their corresponding importance weights. The weighted scores are then averaged across the selected motivations to obtain (TC). Section \ref{emp-importance weights} describes the derivation of these weights.

\subsection{Repository Re-ranking Module}

After computing the technical factor similarity, motivation compatibility, and team dynamics compatibility scores, candidate repositories are re-ranked by combining these scores into a single recommendation score. First, the motivation compatibility score and team dynamics compatibility score are averaged to obtain an overall human factor compatibility score:

\begin{equation}
HF =
\frac{MC + TC}{2},
\end{equation}

where $HF$ denotes the human factor compatibility score, $MC$ is the motivation compatibility score, and $TC$ is the team dynamics compatibility score.

The final repository score is then computed as:

\begin{equation}
Score =
\alpha TS + (1-\alpha)HF,
\end{equation}

where $TS$ denotes the technical factor similarity score obtained from the GHTRec baseline, $HF$ is the human factor compatibility score, and $\alpha \in [0,1]$ controls the relative contribution of technical factor similarity and human factor compatibility. In this study, $\alpha$ was set to 0.5, assigning equal importance to technical factor similarity and human factor compatibility. Candidate repositories are finally ranked in descending order of $Score$, and the top-$k$ repositories are returned as recommendations.

\section{Empirical Foundations and Implementation Details} \label{Implementation Details}

This section describes the empirical foundations of the human factor compatibility module and the procedures used to establish its weights, feature thresholds, retrieval limits, and LLM configuration.

\subsection{Selection of Candidate Repository Set} As of Q1 2026, GitHub hosted more than 420 million repositories \cite{github_innovation_graph_repositories_2026}. Searching across the entire platform is computationally expensive and may retrieve many inactive or irrelevant projects. To narrow the search, the system constructs a filtered candidate repository set using the GitHub Repository Search API.

\subsection{Selection of Repository Characteristics}  \label{emp-selection of repo}

\textbf{Motivation-related Repository characteristics.} Our previous survey of 208 software practitioners examined correlations between contributors’ motivations and their preferences for repository characteristics \cite{nirmani2026motivateswhomsurveynewcomers}. Table \ref{tab:motivation_mapping} presents the repository characteristics correlated with each motivation identified in our previous study  \cite{nirmani2026motivateswhomsurveynewcomers}.

\begin{table*}[t]
\caption{Repository characteristics correlated with each motivation based on our empirical study \cite{nirmani2026motivateswhomsurveynewcomers}.}
\label{tab:motivation_mapping}
\centering
\small
\begin{tabular}{lp{10cm}}
\toprule
\textbf{Motivation} & \textbf{Associated Repository Characteristics} \\
\midrule
Learning & Having clear contribution guidelines, Having source code comments \\
Career advancement & Having source code comments, Multilingual documentation support, External project webpage \\
Networking & Having source code comments, Multilingual documentation support, External project webpage \\
Enjoyment & Multilingual documentation support \\
Helping others & Multilingual documentation support \\
Financial incentives & Multilingual documentation support, External project webpage \\
Reputation & Having source code comments, External project webpage \\
\bottomrule
\end{tabular}
\end{table*}

\noindent\textbf{Team Dynamics-related Repository Characteristics. }
Our previous survey of 198 OSS practitioners examined the team dynamics considered during project selection and their correlations with contributors’ motivations \cite{nirmani2026beyond}.
For the team dynamics compatibility sub-module, we selected the repository characteristics reported as exhibiting statistically significant correlations across all seven motivations. Their operational measures are described in Section \ref{Team Dynamics Relevant Repository Characteristics}.

\subsection{Derivation of Importance Weights} \label{emp-importance weights}

\textcolor{black}{To the best of our knowledge, existing OSS project recommendation systems have not explicitly incorporated contributors' motivations or preferred team dynamics. Hence, no established weighting approach was available for these characteristics. We consequently adopted an empirical approach to derive importance weights based on practitioners' preferences identified in our previous studies \cite{nirmani2026beyond,nirmani2026motivateswhomsurveynewcomers}}. 

To quantify the relative importance of repository characteristics for each motivation, we identified participants who reported a high level of a given motivation. For each repository characteristic associated with that motivation, we then calculated the mean preference score based on the corresponding five-point Likert scale responses. The resulting mean scores were then normalised to the range ([0,1]) by dividing each mean score by the sum of the mean scores across all repository characteristics associated with the corresponding motivation:

\begin{equation}
w_{m,c}=
\frac{\bar{x}_{m,c}}
{\sum\limits_{j=1}^{n}\bar{x}_{m,j}}
\label{eq:motivation_weights}
\end{equation}

where $w_{m,c}$ denotes the normalised importance weight of repository characteristic $c$ for motivation $m$, $\bar{x}_{m,c}$ is the average preference score (i.e., the mean Likert-scale response) of repository characteristic $c$ among practitioners who reported a high level of motivation $m$, $j$ is the index of the repository characteristics associated with motivation $m$, and $n$ is the total number of repository characteristics associated with motivation $m$. This normalisation transforms the average preference scores into relative importance weights in the range $[0,1]$, with larger values indicating repository characteristics that practitioners consider more important when selecting an OSS project. The normalised weights satisfy:

\begin{equation}
\sum_{c=1}^{n} w_{m,c}=1.
\label{eq:weight_sum}
\end{equation}

We applied the same procedure separately to the team dynamics-relevant repository characteristics, using their corresponding preference responses. These weights are used in the compatibility calculations described in Sections \ref{Motivation Compatibility Score} and \ref{team dynamics comp-calculation}.

\subsection{Selection of Feature Thresholds and Retrieval Limits} \label{emp-feature_selection}

\textbf{Selection of Activity Observation Window}. We examined repository activity over 30, 60, and 90 day periods. Longer windows captured more historical activity but required more GitHub API requests and processing time. We therefore selected a 30-day observation window as a practical trade-off between capturing recent activity and limiting computational overhead.

\noindent\textbf{Comment Density Threshold}. To establish the normalisation threshold for comment density, we initially retrieved up to 500 non-fork and non-archived GitHub repositories with more than 50 stars and activity after 1 January 2025. We analysed these repositories using the source-file selection and comment-detection procedures described in Section \ref{identfying motivations-project char}.
The resulting mean comment density was 18.70\% (See replication package \cite{nirmani2026technical}). We rounded this value to 20\% and used it as the threshold at which the normalised comment score reaches 1. The score is capped to prevent unusually high comment densities from disproportionately influencing motivation compatibility.

\noindent\textbf{Pull Request Merging Threshold}. To determine the normalisation threshold, pull request merging activity of 500 GitHub repositories were analysed. Although the mean number of merged pull requests during the preceding 30 days was 141.29, the distribution was highly skewed (median = 15). This indicates that a relatively small number of repositories merged exceptionally large numbers of pull requests (See replication package \cite{nirmani2026technical}). Therefore, we selected 30 merged pull requests as a practical normalisation threshold while reducing the influence of highly active outliers. Consequently, repositories that merge fewer than 30 pull requests receive a proportional score between 0 and 1, whereas repositories that merge at least 30 pull requests during the observation window receive the maximum score of 1.0.

\noindent\textbf{Commit retrieval limit for Having Active Members}. To determine an appropriate retrieval
limit, we analysed the 30-day commit activity of 500 GitHub repositories. The mean number of
commits during the observation window was 211 (See replication package \cite{nirmani2026technical}). Therefore, we selected 250 commits as a practical retrieval limit that captures the recent activity of a typical repository while reducing the amount of data retrieved from highly active repositories.

\noindent\textbf{Configuration of LLM-based Reply Assessment}. During prompt development for \texttt{Clarity and Simplicity of Replies}, we iteratively experimented with both zero-shot and few-shot prompting strategies. The final zero-shot prompt was selected because it produced reliable structured evaluations while remaining within the LLM request and token limits.

The final configuration uses \texttt{llama-3.1-8b-instant}\footnote{\url{https://huggingface.co/meta-llama/Llama-3.1-8B-Instruct}} through the Groq API \cite{groqAPI}. During inference, the temperature was set to 0 to produce deterministic outputs. The maximum response length was limited to 120 tokens \textcolor{black}{to limit generation overhead}. The model was instructed to return only a JSON object \textcolor{black}{to support automated parsing, with integer clarity and simplicity ratings between 1 and 5}. To reduce prompt length while preserving the essential conversational context, contributor questions or contexts and maintainer replies were truncated to a maximum of 250 and 180 characters, respectively. The final prompt used for evaluation is shown in Figure \ref{fig:reply_prompt}.

\begin{figure}[t]
\centering
\caption{LLM prompt used to evaluate GitHub maintainer replies for clarity and simplicity.}
\label{fig:reply_prompt}

\begin{tcolorbox}[
    colback=gray!10,
    colframe=gray!40,
    boxrule=0.3pt,
    arc=2mm,
    left=2mm,
    right=2mm,
    top=2mm,
    bottom=2mm,
]
\footnotesize
\begin{verbatim}
You evaluate GitHub maintainer replies.

For each item:
- q = contributor question or context
- r = maintainer reply

Score:

Clarity
1 = confusing
2 = mostly unclear
3 = understandable
4 = clear
5 = very clear

Simplicity
1 = unnecessarily complex
2 = somewhat complex
3 = acceptable
4 = simple
5 = very simple

Return ONLY valid JSON:

{"results":[{"id":1,"clarity":4,"simplicity":5}]}

Items:
[{"id":1,"q":"<contributor context>",
  "r":"<maintainer reply>"}]
\end{verbatim}
\end{tcolorbox}

\end{figure}




\section{Evaluation}\label{evaluation}
\textcolor{black}{Conventional metrics, such as precision and recall, require ground-truth labels indicating which projects are relevant to each user. Such labels were unavailable for assessing compatibility with individual motivations and team dynamics. Constructing these labels would require collecting individual practitioners' preferences for a sufficiently large set of OSS projects and determining whether each project aligns with their personal motivations and preferred team dynamics. These preferences are subjective and may vary across practitioners, making it difficult to establish a reliable and representative set of ground-truth relevance labels at scale.} Hence, to evaluate how OSS practitioners perceive the recommendations generated by our approach, we conducted a user study with 23 participants. User studies are commonly used in software engineering research to obtain direct evidence from practitioners when evaluating developer tools and recommendation systems \cite {di2021development,gao2020technical,silva2019recommending,wei2022api}. \textcolor{black}{This approach allowed us to directly assess practitioners' perceptions of project relevance and their likelihood of contributing, which are central to the objectives of our recommendation system.}

\subsection{Study Setup}

\textcolor{black}{The study comprised two online surveys administered through Qualtrics \footnote{https://www.qualtrics.com/}: an initial survey to collect participant information and determine eligibility, followed by an evaluation survey to assess personalised project recommendations. Qualtrics is an online recruitment platform commonly used in software
engineering research \cite{reid2022software, russo2024navigating, tahaei2023stuck}. The study received approval from the Deakin University Human Research Ethics Committee (reference number: 2024/HE000335). Participation was voluntary, and participants provided consent before completing the surveys. Participants were informed about the study’s purpose and details in the survey preamble.}

\subsubsection{Initial Survey}
\mbox{}\\[1ex]
\textbf{Recruitment.} Participants were recruited through social media such as LinkedIn \footnote{https://www.linkedin.com} and the researchers’ personal networks. The eligibility requirements were that participants were software practitioners aged at least 18 years and able to communicate in English.

\noindent\textbf{Survey questionnaire.} The initial survey collected GitHub username, email address, motivations for contributing to OSS, software industry experience, role held in the software industry, OSS contribution experience, and top 3 OSS roles for those who have OSS experience. The expected time to complete the initial survey was 3-5 minutes.

The motivation question covered seven motivations examined in the preceding studies: learning or gaining new skills, career advancement, networking, enjoyment, gaining reputation, helping the community, and financial incentives \cite{nirmani2026motivateswhomsurveynewcomers,nirmani2026beyond}. Participants could select one or more motivations. Their GitHub usernames enabled the retrieval of repository histories for the technical similarity module, while their selected motivations informed the human factor compatibility module. 

The demographic data of the participants are presented in Table \ref{tab:participant_backgrounds}. 

\begin{table}[t]
\centering
\caption{Participants' demographics distribution. (Participant counts are shown in parentheses.)}
\label{tab:participant_backgrounds}
\small
\begin{tabularx}{\linewidth}{@{}p{0.20\linewidth}X@{}}
\toprule
\textbf{Demographics} & \textbf{Categories (counts)} \\
\midrule
SE experience &
Less than 1 year (2), 1--3 years (2), 4--6 years (17),
7--10 years (1), More than 10 years (1) \\[4pt]
\midrule
SE role &
Full Stack Engineer (11), Frontend Engineer (1),
Backend Engineer (2), Mobile Applications Development Engineer (3),
Quality Assurance Engineer (1), AI/ML Engineer (2),
Data Scientist (1), Other (2) \\[4pt]
\midrule
OSS experience &
No prior contribution experience (6), Less than 1 year (6),
1--3 years (8), 4--6 years (2), 7--10 years (1) \\[4pt]
\midrule
OSS roles (Top 3) &
Project Leader (1), Core Member (5), Active Developer (10),
Peripheral Developer (9), Bug Fixer (9), Bug Reporter (9),
Other (2) \\
\bottomrule
\end{tabularx}

\smallskip
\begin{minipage}{\linewidth}
\footnotesize
\textit{Note.} Participants could select up to three OSS roles; therefore, these counts may exceed the number of participants.
\end{minipage}
\end{table}

\subsubsection{Evaluation Survey}
\mbox{}\\[1ex]
\textbf{Participants.} The initial survey was completed by 25 participants. Two participants were excluded during screening because they had not previously contributed to any GitHub repositories. This resulted in 23 participants. For eligible participants, the supplied GitHub username and selected motivations were used to generate personalised repository recommendations. Participants were subsequently contacted via the email addresses they provided and invited to complete the evaluation survey. GitHub usernames and email addresses were stored securely and separately from evaluation responses, which were analysed in an anonymised form. 

\noindent\textbf{Survey questionnaire.} Eligible participants received a personalised link to an evaluation survey designed to take approximately 15–20 minutes. For each participant, we generated 10 personalised OSS project recommendations \textcolor{black}{based on their responses to the initial survey}. Five recommendations were generated primarily based on technical similarity ($\alpha$=1), while the remaining five incorporated the human factors considered in our approach ($\alpha$=0.5). Thus, each participant evaluated recommendations produced under both conditions \textcolor{black}{in the evaluation survey}. The 10 recommendations were presented in a mixed order without indicating whether they were generated by the technical or human factor-based system. This was intended to minimise potential bias in participants’ ratings \cite{di2021development,alcaraz2022evorecsys}.

\begin{figure*}[t]
    \centering
    \begin{minipage}[t]{0.49\textwidth}
        \vspace{0pt}
        \centering
        \includegraphics[width=\linewidth]{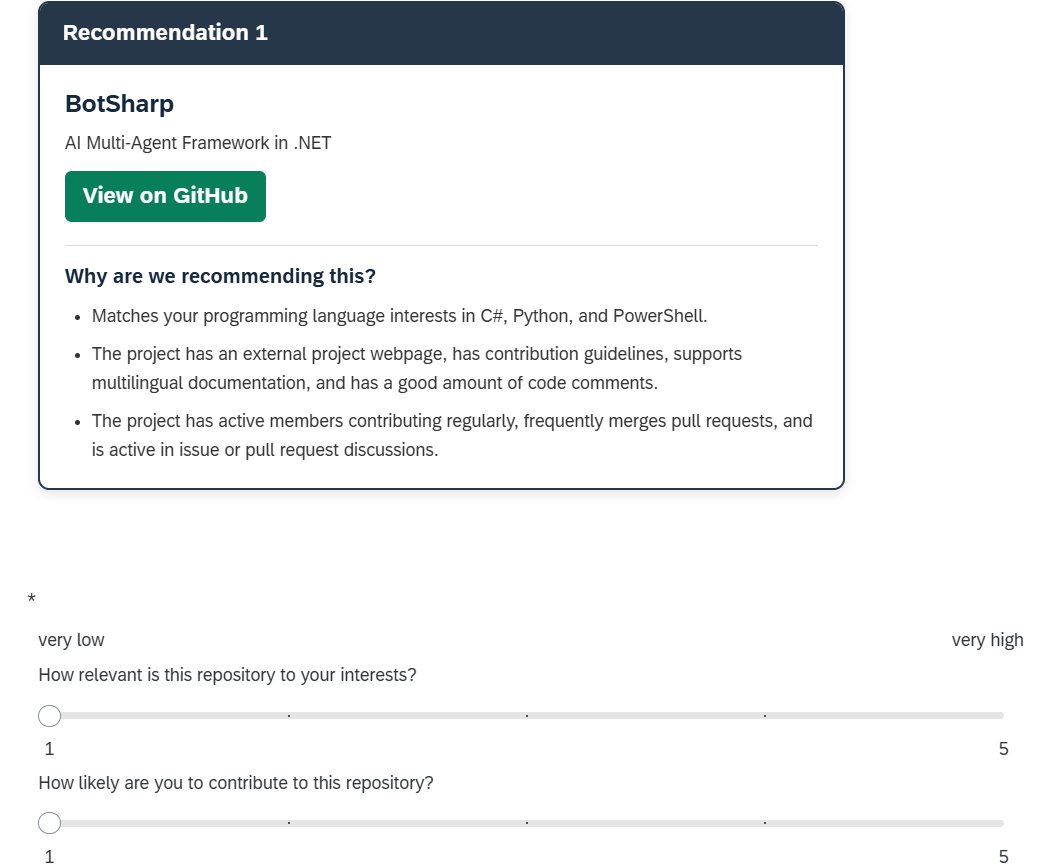}
        
        \small (a) Technical and human factors
    \end{minipage}
    \hfill
    \begin{minipage}[t]{0.49\textwidth}
        \vspace{0pt}
        \centering
        \includegraphics[width=\linewidth]{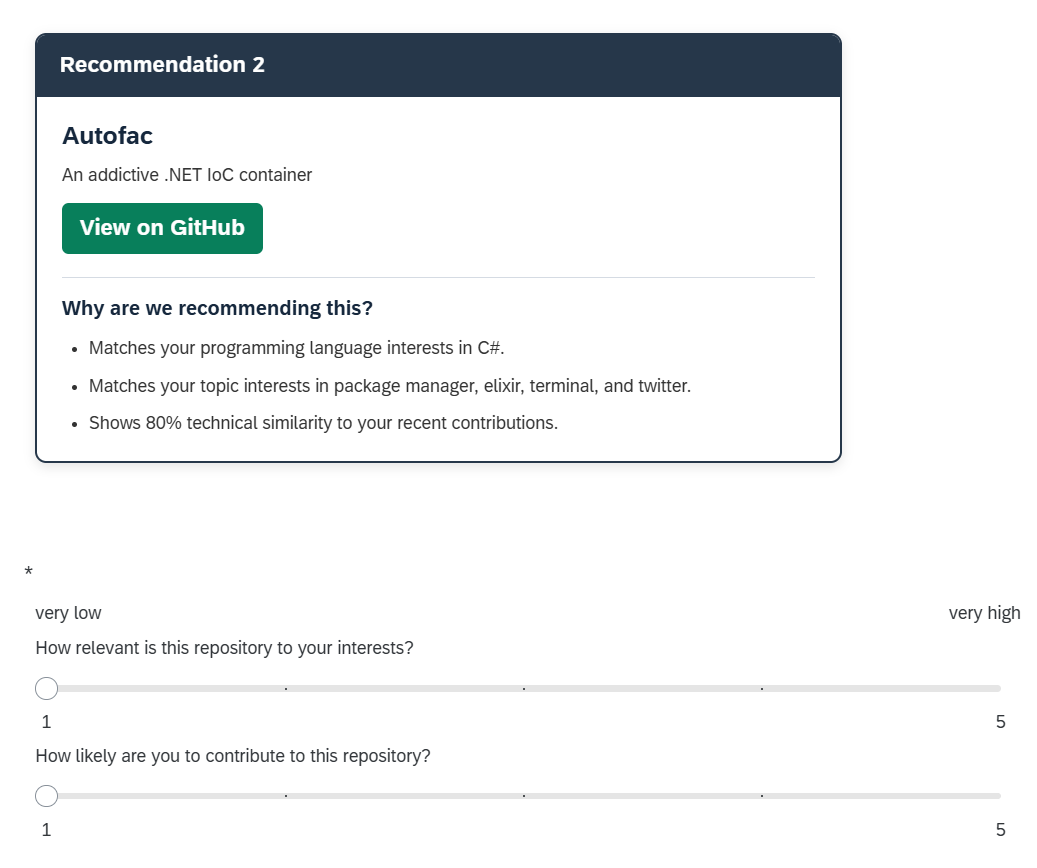}
        
        \small (b) Technical factors only
    \end{minipage}
    \caption{Examples of personalised repository recommendations
    presented in the evaluation survey, including explanation
    statements and rating questions for relevance and contribution
    likelihood.}
    \label{fig:evaluation_survey}
\end{figure*}

For every recommended repository, participants were provided with the repository name, description, GitHub link, and three explanation statements describing why the repository was recommended. For the human factor-based recommendations, 3 explanations covered: (1) programming language match, (2) repository characteristics associated with the participant’s motivations, such as having good contribution guidelines, multilingual documentation, or an external project webpage, and (3) team dynamics characteristics, such as having active member participation, frequently merging pull requests, and the clarity and simplicity of maintainer replies. For the technical recommendations, the 3 explanations covered: (1) programming language match, (2) topic-interest match, and (3) the Technical Similarity (\textit{TS}) Score between the participant and the repository. Figure \ref{fig:evaluation_survey} shows examples of recommendations incorporating both technical and human factors (a) and technical factors only (b), together with their explanation statements and evaluation questions.

\subsection{Evaluation Results}

We analysed the evaluation results using descriptive statistics. This is a commonly adopted approach for reporting and interpreting empirical findings in software engineering research \cite{yang2023topicans,gao2023know,alcaraz2022evorecsys}. Specifically, we calculated the percentage of ratings assigned to each point on the five-point Likert scale and the average rating for each recommendation approach. The results are presented in Table \ref{eval_res}.

\begin{table}[t]
\centering
\caption{Evaluation Results}
\label{eval_res}
\renewcommand{\arraystretch}{1.3}
\setlength{\tabcolsep}{3pt}
\resizebox{\textwidth}{!}{%
\begin{tabular}{|l|cccccc|cccccc|}
\hline
\multirow{2}{*}{Recommendation System} &
\multicolumn{6}{c|}{Relevance} &
\multicolumn{6}{c|}{Contribution Likelihood} \\
\cline{2-13}
& \shortstack{Score\\(1)}
& \shortstack{Score\\(2)}
& \shortstack{Score\\(3)}
& \shortstack{Score\\(4)}
& \shortstack{Score\\(5)}
& \shortstack{Avg.\\Score}
& \shortstack{Score\\(1)}
& \shortstack{Score\\(2)}
& \shortstack{Score\\(3)}
& \shortstack{Score\\(4)}
& \shortstack{Score\\(5)}
& \shortstack{Avg.\\Score} \\
\hline
human factors Based
& 6.96\% & 14.78\% & 30.43\% & 33.04\% & 14.78\% & 3.34
& 10.43\% & 19.13\% & 25.22\% & 37.39\% & 7.83\% & 3.13 \\
\hline
Technical Factors Based
& 5.22\% & 31.30\% & 30.43\% & 23.48\% & 9.57\% & 3.01
& 13.91\% & 41.74\% & 19.13\% & 20.87\% & 4.35\% & 2.60 \\
\hline
\end{tabular}%
}
\end{table}

\subsubsection{Relevance Ratings}

As shown in Table \ref{eval_res}, 47.82\% of the human factors incorporated recommendations received high or very high relevance ratings (scores of 4 or 5), compared to 33.05\% of the technical factor-based recommendations. Conversely, low or very low relevance ratings (scores of 1 or 2) accounted for 21.74\% of the human factor-based recommendations, compared to 36.52\% of the technical factor-based recommendations. These results indicate that participants perceived recommendations incorporating their motivations and team dynamics preferences as more relevant to their interests than those based solely on technical factors. Figure~\ref{fig:rq1-relevance-heatmap} shows the participant-level relevance ratings for both recommendation approaches, with darker cells indicating higher ratings.

\begin{figure}[t]
\centering

\definecolor{rating1}{gray}{0.96}
\definecolor{rating2}{gray}{0.80}
\definecolor{rating3}{gray}{0.60}
\definecolor{rating4}{gray}{0.36}
\definecolor{rating5}{gray}{0.12}

\begin{tikzpicture}[
    x=0.68cm,
    y=-0.30cm,
    font=\scriptsize
]

\fill[black!7]
    (0.50,-3.35) rectangle (5.50,-1.30);
\fill[black!7]
    (5.95,-3.35) rectangle (10.95,-1.30);

\node[align=center,font=\scriptsize\bfseries]
    at (3,-2.30) {Technical + human factors};

\node[align=center,font=\scriptsize\bfseries]
    at (8.45,-2.30) {Technical only};

\node[anchor=east] at (0.23,-0.15) {Participant};

\foreach \col in {1,...,10}{
    \pgfmathsetmacro{\xx}{\col + 0.45*(\col>5)}
    \node at (\xx,-0.15) {R\col};
}

\foreach \ra/\rb/\rc/\rd/\re/\rf/\rg/\rh/\ri/\rj
    [count=\participant from 1] in {
    4/4/5/3/3/5/4/3/4/4,
    5/4/4/5/4/2/5/5/3/2,
    3/3/2/5/3/4/4/5/3/3,
    3/4/4/5/5/3/3/3/4/3,
    5/5/5/1/5/5/5/4/5/5,
    2/3/3/2/3/3/4/4/4/3,
    3/1/2/2/2/4/4/1/3/2,
    3/4/2/3/3/4/4/3/2/2,
    1/2/5/3/4/2/5/5/2/2,
    2/1/1/1/2/2/3/2/2/1,
    3/4/3/3/2/3/4/2/2/2,
    2/2/2/2/2/2/2/2/2/2,
    3/4/3/3/4/4/4/4/4/4,
    4/3/4/4/3/2/3/3/3/2,
    3/1/5/5/3/5/3/3/3/3,
    3/1/2/3/5/2/4/4/2/4,
    3/4/4/3/4/3/2/2/1/3,
    3/5/4/3/4/3/3/2/2/2,
    3/4/3/4/4/4/4/3/3/3,
    4/4/4/4/4/2/3/2/4/4,
    4/4/4/3/5/2/3/1/2/1,
    4/5/4/3/4/2/1/2/3/2,
    4/4/4/4/3/3/2/3/3/3
}{
    \node[anchor=east]
        at (0.23,\participant) {P\participant};

    \foreach \value [count=\col from 1] in {
        \ra,\rb,\rc,\rd,\re,\rf,\rg,\rh,\ri,\rj
    }{
       
        \pgfmathtruncatemacro{\score}{\value}
        \pgfmathsetmacro{\xx}{\col + 0.45*(\col>5)}
        \edef\cellcolour{rating\score}

        \path[
            fill=\cellcolour,
            draw=black!15,
            line width=0.15pt
        ]
            ({\xx-0.46},{\participant-0.45})
            rectangle
            ({\xx+0.46},{\participant+0.45});

        \ifnum\score>3\relax
            \def\celltext{white}
        \else
            \def\celltext{black}
        \fi

        \node[text=\celltext]
            at (\xx,\participant) {\score};
    }
}

\node[anchor=east]
    at (2.65,25.20) {Relevance rating};

\foreach \score in {1,...,5}{
    \pgfmathsetmacro{\lx}{3.20 + (\score-1)*1.05}
    \edef\cellcolour{rating\score}

    \path[
        fill=\cellcolour,
        draw=black!15,
        line width=0.15pt
    ]
        ({\lx-0.40},24.75)
        rectangle
        ({\lx+0.40},25.65);

    \ifnum\score>3\relax
        \def\legendtext{white}
    \else
        \def\legendtext{black}
    \fi

    \node[text=\legendtext]
        at (\lx,25.20) {\score};
}

\end{tikzpicture}

\caption{Participant-level relevance ratings for recommendations from the technical and human-factor recommender (R1--R5) and the technical-only recommender (R6--R10). Each row represents one
participant, and each cell shows a rating on a five-point scale. Darker shading indicates higher relevance. Recommendation positions refer to each participant's personalised set.}
\label{fig:rq1-relevance-heatmap}
\end{figure}

\subsubsection{Contribution Likelihood}

A similar pattern was observed for contribution likelihood. 45.22\% of the human factor-based recommendations received high or very high contribution likelihood ratings, compared to 25.22\% of the technical factor-based recommendations. In contrast, 29.56\% of the human factor-based recommendations received low or very low ratings, whereas this proportion increased to 55.65\% for technical factor-based recommendations. Moreover, Human factor-based recommendations received an average Likert score of 3.13, compared to 2.60 for technical factor-based recommendations. These findings indicate that participants were more inclined to consider contributing to repositories recommended based on human factors along with technical factors than to those recommended using technical factors alone. Figure~\ref{fig:rq2-contribution-heatmap} shows the participant-level contribution likelihood ratings for both recommendation approaches, with darker cells indicating higher ratings.

\begin{figure}[t]
\centering

\definecolor{rating1}{gray}{0.96}
\definecolor{rating2}{gray}{0.80}
\definecolor{rating3}{gray}{0.60}
\definecolor{rating4}{gray}{0.36}
\definecolor{rating5}{gray}{0.12}

\begin{tikzpicture}[
    x=0.68cm,
    y=-0.30cm,
    font=\scriptsize
]

\fill[black!7]
    (0.50,-3.35) rectangle (5.50,-1.30);
\fill[black!7]
    (5.95,-3.35) rectangle (10.95,-1.30);

\node[align=center,font=\scriptsize\bfseries]
    at (3,-2.30) {Technical + human factors};

\node[align=center,font=\scriptsize\bfseries]
    at (8.45,-2.30) {Technical only};

\node[anchor=east] at (0.23,-0.15) {Participant};

\foreach \col in {1,...,10}{
    \pgfmathsetmacro{\xx}{\col + 0.45*(\col>5)}
    \node at (\xx,-0.15) {R\col};
}

\foreach \ra/\rb/\rc/\rd/\re/\rf/\rg/\rh/\ri/\rj
    [count=\participant from 1] in {
    4/4/5/3/3/5/4/3/4/4,
    4/3/3/3/2/2/2/4/3/2,
    2/3/2/4/2/4/3/4/2/2,
    2/4/3/4/3/3/2/3/3/2,
    5/5/4/1/4/3/4/3/5/5,
    4/4/3/4/3/4/4/4/4/4,
    2/1/1/1/1/2/2/1/2/1,
    3/4/2/3/3/4/4/3/2/2,
    1/1/5/2/4/3/5/5/1/2,
    2/1/1/1/2/2/3/2/2/1,
    3/3/2/2/2/2/3/1/2/2,
    2/2/2/2/2/2/2/2/2/2,
    3/4/3/3/3/4/4/4/4/4,
    4/3/5/4/4/4/3/2/2/2,
    3/1/3/5/3/3/3/3/1/3,
    4/2/1/2/3/2/2/4/1/2,
    4/4/4/4/5/2/1/1/1/2,
    4/4/4/3/4/2/2/1/1/2,
    2/3/2/3/3/3/4/2/2/2,
    4/4/4/4/4/2/3/3/4/4,
    4/5/4/4/4/1/2/1/2/1,
    5/4/4/4/4/2/1/2/2/2,
    4/4/4/4/3/2/2/3/2/3
}{
    \node[anchor=east]
        at (0.23,\participant) {P\participant};

    \foreach \value [count=\col from 1] in {
        \ra,\rb,\rc,\rd,\re,\rf,\rg,\rh,\ri,\rj
    }{
        \pgfmathtruncatemacro{\score}{\value}
        \pgfmathsetmacro{\xx}{\col + 0.45*(\col>5)}
        \edef\cellcolour{rating\score}

        \path[
            fill=\cellcolour,
            draw=black!15,
            line width=0.15pt
        ]
            ({\xx-0.46},{\participant-0.45})
            rectangle
            ({\xx+0.46},{\participant+0.45});

        \ifnum\score>3\relax
            \def\celltext{white}
        \else
            \def\celltext{black}
        \fi

        \node[text=\celltext]
            at (\xx,\participant) {\score};
    }
}

\node[anchor=east]
    at (3.15,25.20) {Contribution likelihood};

\foreach \score in {1,...,5}{
    \pgfmathsetmacro{\lx}{3.70 + (\score-1)*1.05}
    \edef\cellcolour{rating\score}

    \path[
        fill=\cellcolour,
        draw=black!15,
        line width=0.15pt
    ]
        ({\lx-0.40},24.75)
        rectangle
        ({\lx+0.40},25.65);

    \ifnum\score>3\relax
        \def\legendtext{white}
    \else
        \def\legendtext{black}
    \fi

    \node[text=\legendtext]
        at (\lx,25.20) {\score};
}

\end{tikzpicture}

\caption{Participant-level contribution likelihood ratings for recommendations from the technical and human-factor recommender (R1--R5) and the technical-only recommender (R6--R10). Each row represents one participant, and each cell shows a rating on a five-point scale. Darker shading indicates a higher likelihood of contributing. Recommendation positions refer to each participant's personalised set.}
\label{fig:rq2-contribution-heatmap}
\end{figure}

\subsubsection{Statistical Significance}

\textcolor{black}{ 
To test whether these differences were statistically significant, we fitted a cumulative link mixed model (CLMM) for each outcome ~\cite{mccullagh1980regression}. Recommendation approach was included as a fixed effect, with a random intercept for each participant to account for repeated ratings from the same person.
CLMM was selected because our evaluation ratings were ordinal (five-point Likert scales) and did not assume equal distances between response categories. Since each participant evaluated multiple recommendations, CLMM accounts for the repeated ratings using a participant-level random intercept. It also allows us to examine the effect of recommendation approach while accounting for individual differences in participants' ratings. CLMM is widely adopted in software engineering research for analysing ordinal data \cite{ayoola2025user,vasconcelos2025generation,lyu2025will}. The analysis code is available in the replication package \cite{nirmani2026technical}. Table \ref{tab:clmm} presents the results.}

\begin{table}[t]
\caption{CLMM results: human factor-based vs.\ technical factor-based recommendations. $N=23$ participants, 230 ratings per outcome.}
\label{tab:clmm}
\begin{tabular}{lccccc}
\hline
Outcome & $\beta$ & SE & $z$ & $p$ & OR [95\% CI] \\
\hline
Relevance & 0.680 & 0.247 & 2.75 & 0.006 & 1.97 [1.22, 3.20] \\
Contribution likelihood & 0.963 & 0.251 & 3.84 & $<$0.001 & 2.62 [1.60, 4.28] \\
\hline
\end{tabular}
\end{table}

\textcolor{black}{Recommendations incorporating human factors received significantly higher ratings than technical factor-based recommendations on both measures. For relevance, the odds of receiving a higher rating were about 2.0 times greater ($\mathrm{OR} = 1.97$, $p = 0.006$), and for contribution likelihood about 2.6 times greater ($\mathrm{OR} = 2.62$, $p < 0.001$). Both effects remain significant after a Bonferroni correction \cite{de2019evolution} for the two outcomes ($\alpha = 0.025$). }

In summary, our evaluation results indicate that considering human factors alongside technical factors improves the perceived relevance of recommended OSS projects and contributors’ likelihood of contributing to them.

\section{Discussion} \label{discussion}
\subsection{human factors Matter For Contribution Intention More Than Project Relevance}
Our evaluation findings suggest that incorporating human factors into OSS project recommendations may have a greater influence on practitioners' likelihood of contributing than on their perceptions of project relevance. For relevance ratings, 47.82\% of recommendations incorporating human factors received high or very high relevance ratings, compared to 33.05\% of recommendations based solely on technical factors. For contribution likelihood, the difference was more pronounced, with 45.22\% of recommendations incorporating human factors receiving high or very high contribution likelihood ratings, compared to 25.22\% of technical factor-based recommendations. Moreover, human factor-based recommendations received higher average ratings for both perceived relevance (3.34 vs. 3.01) and contribution likelihood (3.13 vs. 2.60) compared to technical factor-based recommendations, with a more pronounced difference observed in contribution likelihood. These findings suggest that while human factors can make recommended projects seem more relevant, they may play a greater role in whether practitioners actually want to contribute to them.

This finding aligns with existing literature showing that OSS contributors consider more than technical interests when deciding which projects to join \cite{smirnova2022makes}. For instance, responsive maintainers and welcoming communities have been identified as important signals when choosing OSS projects to contribute \cite{qiu2019signals}. Moreover, the literature has emphasised the the role of psychological safety in sustaining OSS participation \cite{sesari2025safe}. They further identified social barriers, including communication difficulties and insufficient support, that can discourage contributors from participating in OSS \cite{steinmacher2019overcoming}. Research has also highlighted the presence of toxic interactions in OSS discussions \cite{miller2022did}. While existing OSS project recommendation systems primarily focus on technical relevance \cite{xu2023personalized,liao2023graph,lin2022open}, these studies highlight that contributors also consider human factors when deciding whether to join a project. Our findings further suggest that incorporating these human factors into project recommendations may be particularly important for identifying projects that practitioners are willing to contribute to, rather than simply those they find technically relevant. 

These findings also raise questions about how OSS recommendation systems should be evaluated. Existing recommendation approaches commonly assess their performance using technical relevance or recommendation accuracy measures \cite{zhou2021ghtrec,liao2023graph,xu2023personalized}. However, a recommendation that aligns with a practitioner's technical interests may not necessarily translate into an intention to contribute. Our evaluation highlights the importance of assessing both perceived relevance and contribution likelihood, as the two recommendation approaches showed different levels of improvement across these outcomes. However, contribution likelihood reflects practitioners’ self-reported intentions rather than their actual contribution behaviour. Therefore, future longitudinal studies are needed to examine whether these intentions translate into actual contributions to recommended OSS projects.


\textbf{\underline{Implication:}} \textcolor{black}{Technical factors may help contributors identify projects that match their skills and expertise, but technical suitability does not necessarily translate into a willingness to contribute. Previous research shows that developers' project selection is influenced by both their skills and motivations, while their motivations also influence their continued participation \cite{smirnova2022makes,qiu2019signals,steinmacher2019overcoming}. Hence, future OSS recommendation systems could move beyond focusing solely on technical relevance and consider both technical and human factors when recommending suitable projects.}


\subsection{Operationalising human factors as Measurable Repository Characteristics}

While existing literature has identified several human factors that influence OSS project selection, incorporating these findings into automated recommendation systems remains challenging. Unlike technical characteristics such as programming languages and repository topics, human factors such as motivations and team dynamics are not directly available through repository data. Therefore, these factors need to be translated into measurable repository characteristics before they can be incorporated into recommendation systems. In our previous empirical studies, we identified repository characteristics associated with contributors' motivations \cite{nirmani2026motivateswhomsurveynewcomers} and team dynamics that practitioners consider when selecting OSS projects \cite{nirmani2026beyond}. Based on these findings, our approach shows how publicly available GitHub data can be used to measure human factors and include them in OSS project recommendations.

Specifically, we used repository documentation, source code, metadata, commit histories, pull requests, and issue discussions to measure characteristics associated with contributors' motivations and preferred team dynamics. For example, in our approach, \textit{Having Clear Contribution Guidelines } was measured based on the availability of three repository artefacts: a CONTRIBUTING file, issue templates, and pull request templates. The presence of these artefacts indicates that a repository provides contribution-related resources. However, this does not indicate that the guidelines are clear, complete, or helpful to contributors, as our approach does not examine their content. Although our approach uses an LLM to assess the clarity and simplicity of maintainer replies, communication quality may vary across discussions and contributors, making it difficult to capture through a limited sample of interactions. Hence, further research is needed to examine how accurately these indicators reflect the human factors they are intended to capture.

Another consideration when operationalising human factors is the size of the repository and its contributor community. In our approach, we account for these differences by using proportional measures. We also use empirically derived thresholds to normalise characteristics such as pull request merging frequency and reduce the influence of unusually active repositories. However, projects of different sizes may have different patterns of collaboration. For example, merging 20 pull requests may represent substantial activity in a smaller project but relatively little activity in a larger one. Future research could explore whether further considering the size of the repository and its contributor community when normalising these characteristics would improve comparisons across different OSS communities.

\textbf{\underline{Implication:}} Our approach demonstrates how human factors can be measured using repository data and incorporated into OSS recommendation systems. Future research could build on this approach by examining repository characteristics in greater depth, including their quality. It could also consider differences in project and community size to further improve the accuracy of human factor measurements.

\subsection{The Trade-off Between Using Recent Activity and Capturing Established Community Behaviour}

Community engagement changes as OSS projects evolve. The existing literature has shown that development activity and coordination among OSS contributors can vary across release cycles \cite{lindberg2024entrainment}. Similarly, studies have found that OSS contributors may take breaks from contributing for different reasons. While some breaks are related to community issues, such as lack of feedback, governance issues, and difficulties with other members, many are unrelated to the project's collaborative environment \cite{calefato2022will}. This suggests that a decrease in recent activity does not necessarily mean that a project is permanently inactive or that its community is no longer engaged. Therefore, measuring team dynamics requires considering both recent activity and longer-term collaboration patterns.

In our approach, we considered this challenge when selecting the observation window for measuring team dynamics. For example, we examined repository activity over 30, 60, and 90 days, considering the characteristics being measured and the amount of data required. Although longer observation windows captured more historical activity, they also required additional GitHub API requests and processing time. Therefore, we selected observation windows that balanced capturing relevant repository activity with keeping data collection and processing manageable. However, the most suitable observation period may vary depending on the activity and contribution patterns of different OSS communities.

Recent research on OSS contributor retention has highlighted the need to combine short-term and long-term activity measurements, as longitudinal monitoring can introduce additional complexity and effort \cite{feng2026addressing}. One possible approach to capturing longer-term collaboration patterns is to periodically record repository activity rather than repeatedly analysing the entire contribution history. Previous research has demonstrated this approach through a longitudinal study of 1,991 GitHub repositories using 72 monthly snapshots over six years \cite{carruthers2024longitudinal}. The study found that repository characteristics, including contributor activity, commits, and pull requests, changed over time, but not at the same rate. Hence, future OSS recommendation systems could maintain periodic summaries of team dynamics and combine them with recent activity measurements. They could also explore adjusting data collection frequency based on how frequently different repository characteristics change. This could help capture longer-term community behaviour while reducing the need to repeatedly retrieve extensive historical data.

\textbf{\underline{Implication:}} Our approach demonstrates how recent repository activity can be used to measure team dynamics while keeping data collection manageable. Future research could explore combining recent activity with longer-term collaboration patterns through periodic monitoring. 

\subsection{Leveraging LLMs to Capture human factors in OSS Communities}

Our approach primarily uses GitHub repository data to measure human factors, while also using an LLM to assess semantic aspects of maintainer communication, such as the clarity and simplicity of replies. This raises the possibility of extending the use of LLMs to assess other human factors that are difficult to capture through predefined repository metrics. Recent research has shown the potential of LLMs to analyse developer communication and interpret the context of software engineering discussions \cite{coutinho2026leveraging,zhang2025revisiting}. Such capabilities could provide an alternative way to incorporate human factors into existing OSS recommendation systems, particularly for characteristics that require an understanding of repository content rather than numerical measurements alone.

For example, rather than relying only on the presence of contribution guidelines, an LLM could examine their content to assess how clearly they explain the contribution process. Similarly, issue and pull request discussions could be analysed to understand how maintainers respond to contributors, provide feedback, and support newcomers. Our approach already uses an LLM to assess the clarity and simplicity of maintainer replies, demonstrating one way to incorporate such qualitative assessments. Extending the use of LLMs could help existing OSS recommendation systems consider more human factors by analysing repository content directly, rather than relying only on predefined metrics. However, numerical characteristics, such as contribution frequency and pull request activity, may still be better captured through structured repository data.

\textcolor{black}{Beyond capturing human factors, LLMs could also support the explainability of OSS project recommendations by generating personalised explanations of why a particular project is recommended and how its characteristics align with a user's stated motivations and preferences. Recent research has demonstrated the potential of LLMs to generate personalised, natural language explanations for recommender systems, helping users better understand and evaluate recommended items \cite{silva2024leveraging, said2025explaining}.}

However, interpreting human factors through LLMs presents additional considerations. The research has found that LLM performance in analysing developer discussions can vary depending on the model, prompting strategy, and context of the conversation \cite{coutinho2026leveraging}. Furthermore, previous research has highlighted concerns about the validity and reproducibility of LLM-based software engineering research, including challenges related to model transparency and data leakage \cite{sallou2024breaking}. Future research could therefore compare LLM-based assessments with measurements derived from repository data and examine whether combining these approaches improves human factor compatibility and recommendation quality.
\textcolor{black}{ It could also investigate the factual accuracy and usefulness of LLM-generated explanations and whether such explanations help users make more informed project selections.}

\textbf{\underline{Implication:}} LLMs offer a promising direction for incorporating human factors into existing OSS recommendation systems. Future research could explore using LLMs to assess qualitative repository characteristics alongside structured repository metrics, potentially capturing aspects of team dynamics that are difficult to measure through numerical indicators alone. \textcolor{black}{Furthermore, LLM-generated explanations could make recommendations more transparent by showing users how automatically extracted repository characteristics align with their stated motivations and preferences.}

\section{Threats to Validity} \label{threats}
This section discusses potential threats to the validity of our study.
\subsection{Internal Validity} Internal validity concerns potential errors in implementations and biases that may influence the observed evaluation results \cite{nan2025ddasr,gao2020technical}. Our system extends the GHTRec baseline by incorporating additional repository characteristics and combining technical and human factor compatibility scores. Implementation choices and parameter settings may influence the resulting rankings. To mitigate this threat, we selected repository characteristics and derived their importance weights based on findings from our previous empirical studies. We also analysed GitHub repository data to determine practical normalisation thresholds and normalised all feature scores to the range [0,1] to ensure consistent aggregation. Furthermore, we assigned equal importance to technical factors and human factor compatibility when generating human factor-based recommendations. Although these decisions were informed by empirical evidence, future research could investigate how alternative parameter settings influence recommendation results. 

Another potential threat relates to the design of our user study. Each participant evaluated recommendations generated using both technical factors alone and technical factors combined with human factors. To reduce potential bias, we presented the recommendations in a mixed order. However, the explanations provided for the two recommendation approaches were different. Technical factor-based recommendations included three technical reasons, while human factor-based recommendations included one technical reason describing the matching programming languages, one reason related to the contributor's motivations, and one related to team dynamics. \textcolor{black}{We used the same number of reasons for both approaches to keep the recommendation presentations as similar as possible and minimise the possibility that participants could distinguish between the approaches based on differences in how the recommendations were presented.} These differences in explanations may have influenced participants' ratings.

\subsection{External Validity} External validity concerns the extent to which our findings can be generalised to other OSS practitioners and projects \cite{nan2025ddasr}. Our evaluation involved 23 software practitioners with different levels of software engineering and OSS experience, including 17 participants with previous OSS contribution experience. \textcolor{black}{Our sample size is comparable to the typical sample sizes reported in empirical software engineering studies \cite{di2021development,ma2024breaking,almonte2024engineering}.} Although this allowed us to collect feedback from practitioners familiar with software development, the relatively small sample may not fully represent the diversity of the OSS contributor population. Practitioners with different backgrounds, motivations, or levels of OSS experience may evaluate the recommendations differently. Future studies involving a larger and more diverse group of participants could further assess the generalisability of our findings. 

Another threat relates to the repositories considered for recommendation. Our approach focuses on GitHub repositories that meet predefined selection criteria, including at least 2,000 stars and 500 forks and the availability of issues labelled as `good first issue' or `help wanted'. They may exclude smaller, newer, or less active projects that could also be suitable for some practitioners. Furthermore, our approach has only been evaluated using GitHub repositories. Future research could extend the evaluation to a wider range of OSS projects and other collaborative software development platforms.

\subsection{Construct Validity} Construct validity concerns whether the measurements used in our study accurately represent the concepts being investigated \cite{nan2025ddasr,gao2020technical}. Our approach derives these characteristics from previous empirical studies of OSS practitioners' motivations and preferred team dynamics. However, some characteristics can only be measured indirectly. For example, the presence of contribution guidelines does not necessarily indicate that they are clear or useful. Similarly, our LLM-based assessment of maintainer replies considers a limited sample of repository discussions, which may not capture the full range of communication practices within a community. Future research could further validate these measurements against practitioners' direct assessments of repository characteristics.

Another potential threat concerns the measures used in our user study. We evaluated recommendations based on participants' perceived project relevance and self-reported likelihood of contributing, using five-point Likert scales. These measures allow us to understand how practitioners perceive the suitability of recommended projects. However, participants' ratings are subjective and may be influenced by their individual preferences, previous experiences, and familiarity with the recommended projects. Moreover, reported contribution likelihood does not necessarily indicate that a participant will make an actual contribution. Therefore, our findings reflect practitioners' perceptions and intentions rather than observed contribution behaviour. Future longitudinal evaluations could investigate whether recommendations that incorporate human factors lead to actual OSS contributions.

\section{Conclusion \& Future Work} \label{conclusion}
In this study, we proposed a human factor-aware OSS project recommendation approach that considers contributors' motivations and preferred team dynamics alongside technical factors. Building on the existing GHTRec recommendation approach \cite{zhou2021ghtrec}, we introduced a human factor compatibility module that incorporates findings from our previous empirical studies of \textcolor{black}{208 and 198} OSS practitioners \cite{nirmani2026beyond,nirmani2026motivateswhomsurveynewcomers}. Specifically, we translated repository characteristics associated with contributors' motivations and team dynamics into measurable features using GitHub repository metadata, documentation, source code, commit histories, pull requests, and issue discussions. These features were then used to calculate motivation and team dynamics compatibility scores, which were combined with technical factors to re-rank candidate repositories. Through this approach, we demonstrated how human factors identified in empirical studies can be incorporated into an automated OSS project recommendation system.

We evaluated the proposed approach through a user study involving 23 software practitioners, comparing recommendations based solely on technical factors with those incorporating both technical factors and human factors. The results showed that recommendations incorporating human factors received higher ratings for both perceived project relevance and likelihood of contributing. In particular, 47.82\% of human factor-based recommendations received high or very high relevance ratings, compared to 33.05\% of technical factor-based recommendations. Similarly, 45.22\% of human factor-based recommendations received high or very high contribution likelihood ratings, compared to 25.22\% of technical factor-based recommendations. The larger difference observed in contribution likelihood suggests that considering human factors may be particularly important when recommending projects that practitioners are interested in contributing to, rather than simply projects they consider technically relevant. These findings highlight the potential value of extending OSS recommendation systems beyond technical factors to consider contributors' motivations and preferences for collaborative environments.

Several directions remain for future research. First, although our approach uses observable repository characteristics to represent human factors, these measurements could be refined to better capture the quality of repository documentation and community interactions. Future work could investigate the use of LLMs to analyse qualitative aspects of repository content alongside structured GitHub metrics. The measurement of team dynamics could be extended by combining recent repository activity with longer-term collaboration patterns. Periodic monitoring and observation windows adapted to different repository characteristics could help capture changes in OSS communities over time. Further investigation of alternative feature normalisation strategies and the relative weights assigned to technical factors and human factor compatibility could also improve the recommendation approach.

\bibliographystyle{ACM-Reference-Format}
\bibliography{ref}
\appendix

\end{document}